\documentclass[
    reprint,
    amsmath,amssymb,
    aps,
    unsrtbib,
    nofootinbib,
    floatfix,
]{revtex4-2}

\usepackage{placeins}
\usepackage{hyperref}
\hypersetup{
pdfborder={0 0 1},
  colorlinks=true,
  linkcolor=blue,
  citecolor=blue,
  urlcolor=blue,
}
\usepackage{soul}
\usepackage{xcolor} 
\usepackage{makecell}

\usepackage{graphicx}%
\usepackage{caption}
\usepackage{subcaption}
\usepackage{dcolumn}%
\usepackage{bm}%

\usepackage{booktabs}
\usepackage{tikz}
\usepackage{float}
\usetikzlibrary{positioning,arrows.meta}

\definecolor{darkpink}{RGB}{199,21,133}

\definecolor{lightblue}{rgb}{0.1, 0.5, 1.0}

\usepackage[autostyle, english = american]{csquotes}
\MakeOuterQuote{"} 

\begin{document}

\title{Exploring the interplay between focused tests and neural simulation-based inference in particle physics}

\author{Chandramauli Agrawal}
\email{chandramauli.agrawal@cern.ch}
\affiliation{Indian Institute of Technology Hyderabad, Kandi, Sangareddy - 502285, Telangana, India}

\author{Aishik Ghosh}
\email{AishikGhosh@physics.gatech.edu}
\affiliation{School of Physics, Georgia Institute of Technology, Atlanta, GA 30332, USA}
\affiliation{Lawrence Berkeley National Laboratory, Berkeley, CA 94720, USA}

\author{Saranya Samik Ghosh}
\email{saranya.ghosh@phy.iith.ac.in}
\affiliation{Indian Institute of Technology Hyderabad, Kandi, Sangareddy - 502285, Telangana, India}

\begin{abstract}
Neural simulation-based inference (NSBI) and focused test statistics (FTS) have each been shown to improve the sensitivity of frequentist composite hypothesis tests, such as those underlying measurements at collider experiments, but they act on different parts of the inference pipeline. NSBI builds the test statistic directly from high-dimensional, per-event data, replacing lossy low-dimensional histogram summaries with a learned likelihood ratio. FTS instead replaces the likelihood-ratio statistic (LRS) with one that concentrates statistical power in physics-motivated regions of parameter space, without sacrificing frequentist coverage. It is neither obvious whether FTS offers complementary gains once an analysis has been optimized with NSBI, nor how the two interact computationally. We study these questions in the context of an off-shell Higgs boson measurement, and compare all four combinations of histogram or NSBI analysis with the LRS or FTS. We find that the gains are meaningfully complementary: the NSBI-based FTS analysis yields 16\% shorter $95\%$ confidence intervals than NSBI-based LRS, and 18\% shorter intervals than the histogram-based FTS analysis in our studied settings. Between the NSBI analyses, the Neyman construction for the FTS adds only a small computational cost relative to that for the LRS, and it automatically accounts for any biases in the learned density-ratio estimate.
\end{abstract}

\maketitle

\section{Introduction}
\label{sec:intro}
Particle physics increasingly relies on large collaborative experiments, which require meticulous design and calibration of detector subsystems and the optimization of simulation and reconstruction algorithms. The common goal of these efforts is to improve the sensitivity of the downstream physics analyses, such as searches for new physics and precision measurements. While detector operations, calibrations and other upstream tasks vary significantly between experiments, the final statistical inference, particularly for the measurement of physics parameters, shares common principles rooted in frequentist hypothesis testing. Recently, innovations in this final step have emerged that leverage machine learning and promise to improve the sensitivity of an analysis significantly, in ways complementary to upstream efforts to improve data quality.

Consider precision measurements of Standard Model (SM) parameters, which have become a general-purpose approach for stress-testing our current understanding of particle physics. They are posed as hypothesis-testing problems, in which the compatibility of the observed data is tested against different possible values of the parameter. Since the parameter can typically take infinitely many values, this is a composite hypothesis test, and a confidence interval at a fixed confidence level, such as 68\% or 95\%, is constructed to indicate the region of compatibility, conventionally using the likelihood-ratio statistic (LRS)~\cite{cowan1998statistical,Cranmer:2014lly}. While the Neyman--Pearson lemma guarantees that the likelihood ratio between two simple hypotheses is a sufficient one-dimensional summary for optimal hypothesis testing, this does not extend to composite tests.

Traditionally, analyses compress the high-dimensional data into a single summary observable whose density is estimated with a histogram. Neural simulation-based inference (NSBI) instead trains neural networks to estimate likelihood ratios directly from high-dimensional, per-event data, without collapsing it to a single observable or binning it~\cite{Cranmer:2015bka,Brehmer:2018eca,Brehmer:2019xox}. For a simple-vs-simple test, a histogram of a classifier score loses little information, because the ideal score of a classifier trained to separate two hypotheses is a monotonic function of the likelihood ratio~\cite{Cranmer:2015bka}. Only the binning then loses information, which is typically a small effect. The advantage of NSBI arises for composite hypotheses, where the optimal summary changes with the parameter of interest~\cite{Cranmer:2015bka,Baldi:2016fzo,ghosh_uncertainty_2021}. This is of particular concern in the presence of non-linear effects, as in effective field theory studies~\cite{Brehmer:2018eca,Brehmer:2019xox}, and in single-parameter measurements with signal--background interference~\cite{Ghosh_jrjc_proc}. A prominent example is the measurement of the off-shell Higgs boson signal strength $\mu$, where interference between signal and background contributes a term proportional to $\sqrt{\mu}$. The shape of the event distribution then changes non-linearly with $\mu$, so the most sensitive observable differs between values of $\mu$ and no single fixed observable is optimal across the whole range~\cite{Ghosh_jrjc_proc} (the non-linear effect on the total expected number of events is shown in Fig.~\ref{fig:nu_vs_mu}). For this reason, the ATLAS experiment recently designed and applied the first NSBI analysis, estimating probability density ratios directly from high-dimensional data and performing an unbinned fit of the parameter, and achieved a significant improvement over its previous measurement based on a summary histogram of the data~\cite{ATLAS:2025clx,ATLAS:2024jry}.

Separately, the focused test statistic (FTS) was recently developed for composite hypothesis testing. It concentrates the power of the test in physics-motivated regions of the parameter space, with critical values estimated by machine-learned quantile regression to guarantee frequentist coverage~\cite{Carzon:2025isu}. This raises new questions. Are the gains from the two approaches complementary? How should a combined analysis be optimized? How does the combination scale computationally? Since both unbinned NSBI and the FTS increase the computational cost compared to a traditional histogram-based analysis using the LRS, the combination is only practical if its cost remains manageable. While such combinations have been studied for similar test statistics in other domains~\cite{dalmasso_likelihood-free_2024,Carzon:2025trust}, the combination of the FTS with the NSBI implementation used in particle physics is of particular interest to the field.

We study these questions in the canonical setting of off-shell Higgs boson production, closely following the ATLAS NSBI study~\cite{ATLAS:2025clx} but using a similar, publicly available simulated dataset from Refs.~\cite{Ghosh:2025fma,Benevedes:2026oof}. We compare all four combinations of a histogram-based or NSBI analysis with the LRS or the FTS. Section~\ref{sec:method} describes the dataset, the statistical framework, the combination of the FTS with NSBI and the choice of focus function. Section~\ref{sec:results} presents the results comparing different analysis approaches in terms of precision, robustness and computational cost. Section~\ref{sec:conclusion} summarizes our conclusions.

\section{Background and Methodology}
\label{sec:method}

\subsection{Dataset}
\label{sec:dataset}
\begin{figure}[tb]
    \centering
    \includegraphics[width=\linewidth]{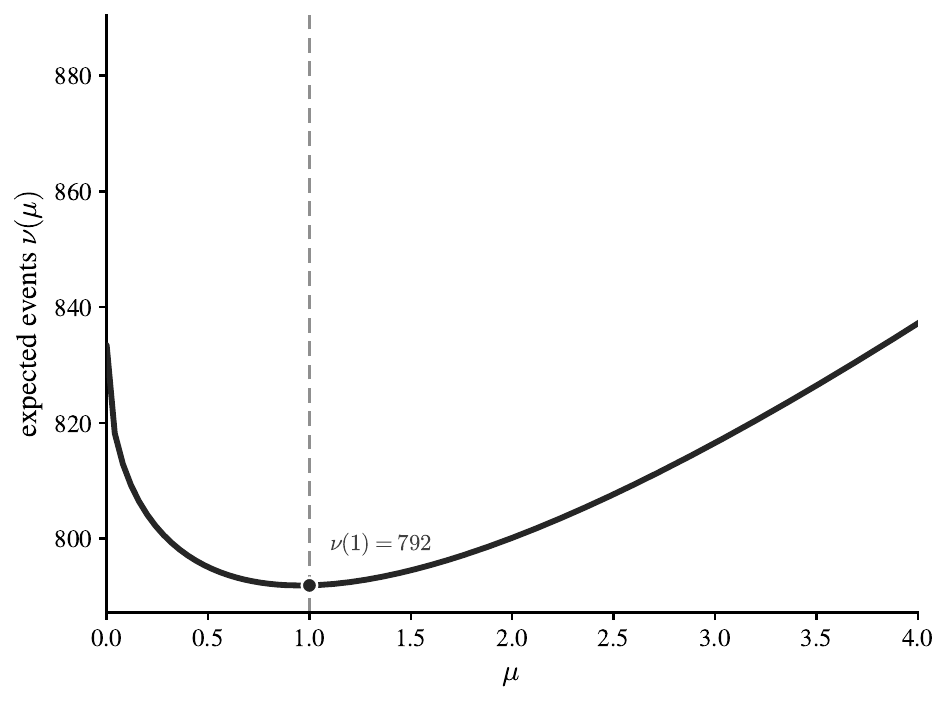}
    \caption{Expected number of events $\nu(\mu)$ for $L=140~\mathrm{fb}^{-1}$, with $\nu(1)=\,$792. The dependence on $\mu$ is not linear because of interference between the signal and background processes.}
    \label{fig:nu_vs_mu}
    \end{figure}

We use the same physics dataset as Ref.~\cite{Benevedes:2026oof}, originally produced for Ref.~\cite{Ghosh:2025fma}. It describes off-shell Higgs boson production in gluon fusion with decay to a four-lepton final state, including interference with the continuum background, $gg (\rightarrow H^*) \rightarrow ZZ \rightarrow 4\ell$. A total of 2.9 million weighted events are simulated for the signal-only (S), background-only (B), interference-only (I), and full signal--background--interference (SBI) contributions, at the SM signal strength, $\mu=1$.
Each event carries the matrix-element information needed to reweight between these contributions and to arbitrary values of $\mu$. The samples are split into training, validation and test sets (70\%, 15\% and 15\%) before reweighting, to prevent data leakage. For an integrated luminosity $L=140~\mathrm{fb}^{-1}$, the expected number of events in a pseudo-experiment\footnote{In high-energy physics, pseudo-experiments are often called toys, and we use the two terms interchangeably, as in the notation $w_i^{\rm toy}$ for the event weights of a pseudo-experiment.} is 792 at $\mu=1$ (Fig.~\ref{fig:nu_vs_mu}). The networks take 17 input variables: the transverse momentum $p_T$, pseudorapidity $\eta$, azimuthal angle $\phi$ and energy of each of the four leptons, and their invariant mass $m_{4\ell}$.

The signal strength is required to be non-negative, which introduces boundary effects near $\mu=0$. Since this study concerns the sensitivity of the analysis when the true signal strength is in the neighborhood of the SM point, we do not treat these boundary effects specially, but we do report results for $\mu_{\mathrm{true}}$ near 0. The studied range of $\mu$ is $[0,4]$, scanned on a grid with spacing 0.04. To avoid clipping at the upper edge in the calculation of the critical values and the interval lengths, the grid is extended to $[0,6]$, since a pseudo-experiment generated at $\mu_{\mathrm{true}}=4$ often has its maximum-likelihood estimate $\hat\mu$, and an interval bound, above 4.

\subsection{Statistical framework}
All methods in this paper share one structure, a likelihood $\mathcal{L}(\mu)$ for a dataset $\mathcal{D}$, evaluated on a grid $\{\mu_k\}$ of the signal strength $\mu$, and two test statistics that are functions of $\mathcal{L}$ only.

\begin{figure}[tb]
    \centering
    \includegraphics[width=\linewidth]{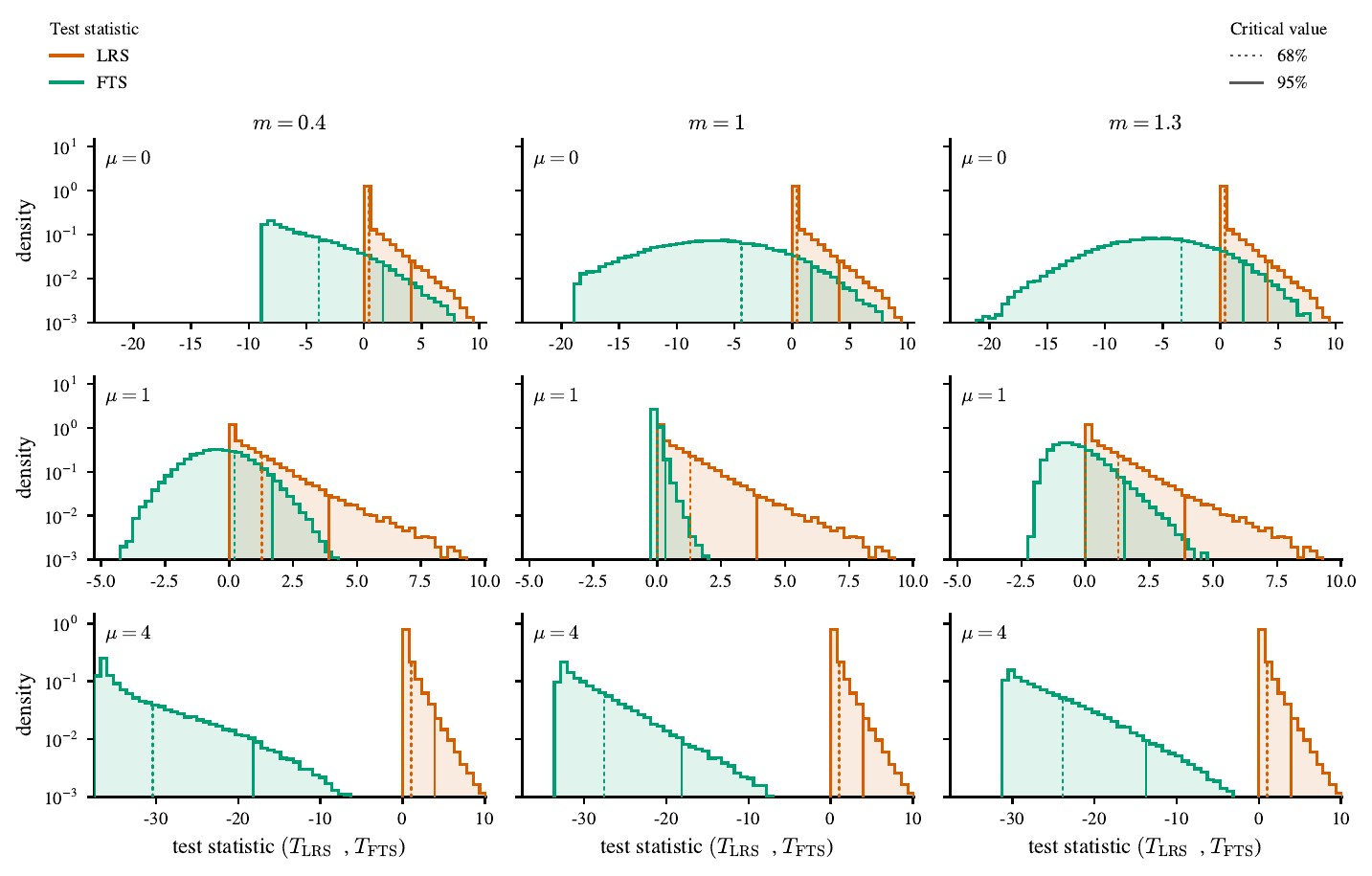}
    \caption{Distributions of the LRS (orange) and FTS (green) test statistics for $5\times10^4$ NSBI pseudo-experiments generated at $\mu_{\mathrm{true}}=0$, 1 and 4 (rows), for focus functions centered at $m=0.4$, 1 and 1.3 (columns; $s=0.1$, $\kappa=10$). Dotted and solid lines mark the 68\% and 95\% critical values. The LRS distribution does not depend on the focus function.}
    \label{fig:test_stat_distributions}
\end{figure}

\paragraph{Test statistics.}
The likelihood-ratio statistic (LRS) is
\begin{equation}
  \begin{split}
    T_{\rm LRS}(\mathcal{D};\mu_0) &= -2\log\Big[\frac{\mathcal{L}(\mu_0)}{\max_{\mu}\mathcal{L}(\mu)}\Big]\\
      &= -2\Big[\log\mathcal{L}(\mu_0)-\max_{\mu}\log\mathcal{L}(\mu)\Big].
  \end{split}
  \label{eq:T_lrs}
\end{equation}
The focused test statistic (FTS)~\cite{Carzon:2025isu} replaces the maximum by a focus-weighted integral of the likelihood over the parameter space:
\begin{equation}
  \begin{split}
    T_{\rm FTS}(\mathcal{D};\mu_0)
      &= -2\log\Big[\frac{\mathcal{L}(\mu_0)}{\int_\Theta \mathcal{L}(\mu)f(\mu)\,d\mu}\Big]\\
      &\approx -2\Big[\log\mathcal{L}(\mu_0)\\
      &\qquad\quad - \log\sum_k e^{\,\log\mathcal{L}(\mu_k)+\log\left(f(\mu_k)\Delta\mu\right)}\Big],
  \end{split}
  \label{eq:T_fts}
\end{equation}
where $\Theta=[0,6]$ is the range of the $\mu$ grid, on which the integral is evaluated with a logsumexp. Any factor of $\mathcal{L}$ that is independent of $\mu$ cancels in both statistics, and since both are functions of the same $\mathcal{L}(\mu)$, they are computed from the same pseudo-experiments in our studies. Unlike $T_{\rm LRS}\ge0$, $T_{\rm FTS}$ can be negative, since $\mathcal{L}(\mu_0)$ can exceed the focus-weighted integral. Only its quantiles enter the construction. Figure~\ref{fig:test_stat_distributions} shows distributions of both test statistics, together with the critical values defined below.

\paragraph{Focus function.}
The FTS depends on the choice of the focus function $f$. We use a Student-$t$ family,
\begin{equation}
  f(\mu)\propto\Big[1+\tfrac{1}{\kappa}\Big(\tfrac{\mu-m}{s}\Big)^2\Big]^{-(\kappa+1)/2},
  \label{eq:focus}
\end{equation}
with center $m$, scale $s$ and $\kappa$ degrees of freedom ($\kappa=1$ is a Cauchy distribution, $\kappa\to\infty$ a Gaussian). The scale sets the width of $f$. In the figures, we indicate this width by the half-width at half-maximum, $w=s\sqrt{\kappa\,(2^{2/(\kappa+1)}-1)}$, which is $w=s$ for $\kappa=1$. The normalization of $f$ can be ignored because it merely introduces a constant offset that is absorbed when the critical values are estimated. The parameters are chosen as described in Sec.~\ref{sec:focus_opt}.

\begin{figure}[tb]
    \centering
    \includegraphics[width=\linewidth]{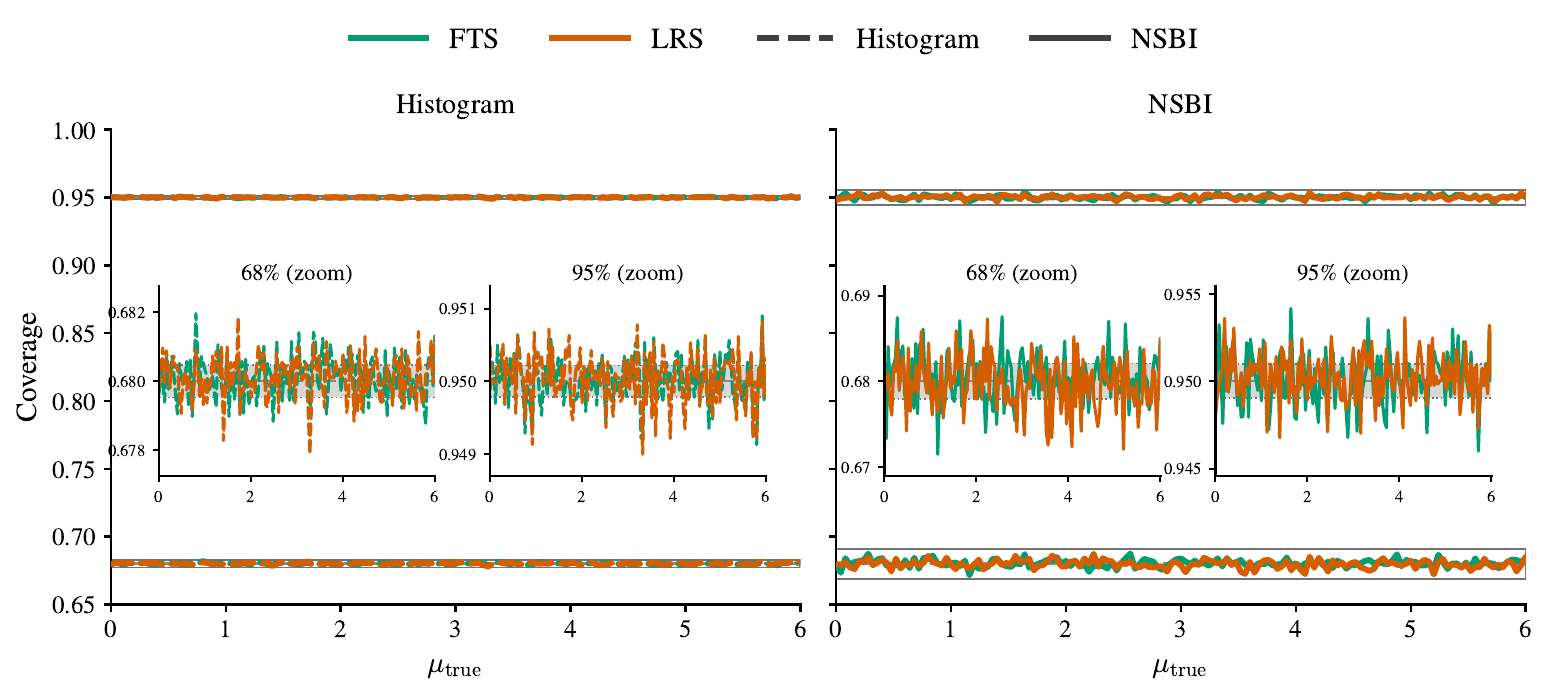}
    \caption{Coverage of the 68\% and 95\% confidence intervals as a function of $\mu_{\mathrm{true}}$ for the FTS (green) and LRS (orange), in the histogram (left, dashed) and NSBI (right, solid) analyses. All four reach the nominal coverage over the full $\mu$ grid. The gray bands show the $\pm1\sigma$ binomial statistical uncertainty.}
    \label{fig:coverage_vs_mu}
\end{figure}

\paragraph{Critical values and confidence intervals.}
For $T\in\{T_{\rm LRS},T_{\rm FTS}\}$, the critical value $C_{\mu_0}$ is the $(1-\alpha)$ quantile of $T(\mathcal{D};\mu_0)$ for $\mathcal{D}\sim p(\cdot\mid\mu_0)$, which we estimate from pseudo-experiments generated at $\mu_0$. The confidence interval is then obtained by test inversion,
\begin{equation}
  I(\mathcal{D})=\{\mu_0 : T(\mathcal{D};\mu_0)<C_{\mu_0}\},
  \label{eq:interval}
\end{equation}
which by construction satisfies $P\big(\mu_0\in I(\mathcal{D})\,\big|\,\mu_0\big)\ge 1-\alpha$. This procedure, calibrating the test at every $\mu_0$ and collecting the values that are not rejected, is the Neyman construction~\cite{neyman_outline_1937,Cranmer:2014lly}. We use the Neyman construction rather than Wilks' asymptotic result for the LRS because the analysis is not in the asymptotic regime, as in the ATLAS analyses~\cite{ATLAS:2023dnm,ATLAS:2025clx}. The same procedure also ensures coverage for the FTS, and Fig.~\ref{fig:coverage_vs_mu} confirms that both statistics reach the nominal coverage in both analyses. While errors in the neural-network estimates of the density ratios can bias the test statistic, the Neyman construction calibrates the critical values for the statistic as it is actually computed. Such errors can therefore reduce the power of the test but not its coverage. The estimation of the critical values could be accelerated with quantile regression~\cite{Carzon:2025isu}. However, for a single parameter of interest we find the traditional Monte Carlo approach to be feasible.


\subsection{Likelihoods}
The histogram and NSBI analyses differ only in the likelihood $\mathcal{L}(\mu)$ that enters the test statistics.
\paragraph{Histogram analysis.}
The histogram analysis uses the four-lepton invariant mass $m_{4\ell}$ over the full range of the sample, in 40 uniform bins. The count $n_b$ in bin $b$ is Poisson distributed with mean $\nu_b(\mu)$:
\begin{equation}
  \log\mathcal{L}_{\rm Hist}(\mu)=\sum_b\Big[n_b\log\nu_b(\mu)-\nu_b(\mu)-\log(n_b!)\Big].
  \label{eq:ell_bin}
\end{equation}
The last term is independent of $\mu$ and cancels in Eqs.~\eqref{eq:T_lrs} and~\eqref{eq:T_fts}.

\paragraph{NSBI analysis.}
The NSBI analysis uses the semi-parametric formulation of Ref.~\cite{ATLAS:2025clx}, with the background instead of the signal as reference density, as in Ref.~\cite{Benevedes:2026oof}. The model is a mixture of signal $S$, interference $I$ and background $B$,
\begin{equation}
  p(x\mid\mu)=\frac{\mu\,\nu_S\,p_S(x)+\sqrt{\mu}\,\nu_I\,p_I(x)+\nu_B\,p_B(x)}{\nu(\mu)},
  \label{eq:model}
\end{equation}
where $\nu_S$, $\nu_B$ and $\nu_{SBI}$ are the expected numbers of events of the corresponding processes at $\mu=1$ for the integrated luminosity $L$, the interference term is defined by $\nu_I\,p_I=\nu_{SBI}\,p_{SBI}-\nu_S\,p_S-\nu_B\,p_B$, and the total expected number of events, which we refer to as the rate, is
\begin{equation}
  \nu(\mu)=\mu\,\nu_S+\sqrt{\mu}\,\nu_I+\nu_B.
  \label{eq:nu}
\end{equation}
Two classifiers, $S$ vs.\ $B$ and $SBI$ vs.\ $B$, trained on balanced samples, give the per-event ratios $r_S=p_S/p_B$ and $r_{SBI}=p_{SBI}/p_B$ from $s(x)/(1-s(x))$, where $s(x)$ is the classifier output. The classifiers, their inputs and their training are the same as in Ref.~\cite{Benevedes:2026oof}. Inserting these into Eq.~\eqref{eq:model} gives the density ratio to the background,
\begin{equation}
\begin{split}
  r(x;\mu) &\equiv \frac{p(x\mid\mu)}{p_B(x)} = \frac{1}{\nu(\mu)}\Big[(\mu-\sqrt{\mu})\,\nu_S\,r_S(x)\\
  &\qquad+\sqrt{\mu}\,\nu_{SBI}\,r_{SBI}(x)+(1-\sqrt{\mu})\,\nu_B\Big].
\end{split}
  \label{eq:r_mu}
\end{equation}
Combining this per-event ratio with a Poisson term for the number of events gives the extended (rate $\times$ shape) likelihood for $N$ events,
\begin{equation}
    \mathcal{L}_{\rm NSBI}(\mu)
      =\frac{\nu(\mu)^N e^{-\nu(\mu)}}{N!}\prod_{i=1}^{N}p(x_i\mid\mu).
  \label{eq:ell_pre_nsbi}
\end{equation}
Taking the background density $p_B$ (the $\mu=0$ hypothesis) as the reference, with the shape-only likelihood $\mathcal{L}_B^{\rm shape}=\prod_i p_B(x_i)$, and using $p(x_i\mid\mu)=r(x_i;\mu)\,p_B(x_i)$, we can write
\begin{equation}
  \begin{split}
    \frac{\mathcal{L}_{\rm NSBI}(\mu)}{\mathcal{L}_B^{\rm shape}}
      &=\frac{\nu(\mu)^N e^{-\nu(\mu)}}{N!}\prod_{i=1}^{N}r(x_i;\mu),\\
     \log \left(\frac{\mathcal{L}_{\rm NSBI}(\mu)}{\mathcal{L}_B^{\rm shape}}\right) & = -\nu(\mu)+ N \log\nu(\mu)\\
      &\quad + \sum_{i=1}^N \log r(x_i; \mu) - \log N!.
  \end{split}
  \label{eq:ell_nsbi}
\end{equation}
The terms $-\nu(\mu)$ and $N\log\nu(\mu)$ carry the rate information and are the counterpart of the bin-by-bin terms in Eq.~\eqref{eq:ell_bin}, while $\log N!$ does not depend on $\mu$. For weighted events the expression becomes
\begin{equation}
  \begin{split}
       \log \left(\frac{\mathcal{L}_{\rm NSBI}(\mu)}{\mathcal{L}_B^{\rm shape}}\right) & = -\nu(\mu)- \log N!\\
       &\quad+\sum_{i=1}^{N_{\rm sim}}w_i^{\rm toy}\log\big[\nu(\mu)\,r(x_i;\mu)\big],
  \end{split}
  \label{eq:ell_nsbi_toys}
\end{equation}
with $N=\sum_i w_i^{\rm toy}$, where the sum runs over all $N_{\rm sim}$ simulated events (most have $w_i^{\rm toy}=0$), and now $\log\mathcal{L}_B^{\rm shape}=\sum_i w_i^{\rm toy}\log p_B(x_i)$, which is never evaluated because it cancels in the test statistics (Sec.~\ref{sec:fts_nsbi}).

\subsection{Pseudo-experiments}
\label{sec:pseudo}
The critical values and the interval lengths are estimated from pseudo-experiments. At each $\mu_0$, they are drawn from the simulated events with Asimov weights $w_i^{\rm Asimov}(\mu_0)=L\,w_i(\mu_0)$, where $w_i(\mu_0)$ is the event weight of simulated event $i$ at $\mu_0$, so that $\nu(\mu_0)=\sum_i w_i^{\rm Asimov}$.
Two equivalent samplers are used:
\begin{enumerate}
  \item[(i)] an independent Poisson count
    $w_i^{\rm toy}\sim{\rm Pois}\big(w_i^{\rm Asimov}\big)$ for every
    simulated event (following Ref.~\cite{ATLAS:2025clx}), or
  \item[(ii)] a total $k\sim{\rm Pois}\big(\nu(\mu_0)\big)$ followed by
    $k$ draws with replacement, with probabilities
    $w_i^{\rm Asimov}/\nu(\mu_0)$, where each draw adds one event, so an event drawn $n$ times has
    $w_i^{\rm toy}=n$ (Appendix~\ref{app:sampler}).
\end{enumerate}
They provide the same distributions, because the sum of independent Poisson counts is Poisson with mean $\sum_i w_i^{\rm Asimov}=\nu(\mu_0)$, and conditioned on their sum the counts are multinomial with probabilities $w_i^{\rm Asimov}/\nu(\mu_0)$. Both samplers require $w_i^{\rm Asimov}\ge 0$.\footnote{Simulated samples with negative event weights can be handled by generating the pseudo-experiments from a reference sample with only positive weights, reweighted to $\mu_0$, following Ref.~\cite{ATLAS:2025clx}.}
The results shown use sampler (i), following the convention of Ref.~\cite{ATLAS:2025clx}. Sampler (ii) was used during the initial development.
The histogram analysis uses the same simulated sample of about 2.9 million events to obtain the expected bin contents $\nu_b(\mu_0)$, and generates its pseudo-experiments directly as Poisson counts in each bin, $n_b\sim{\rm Pois}(\nu_b(\mu_0))$.

\subsection{FTS with NSBI}
\label{sec:fts_nsbi}
Combining the FTS with NSBI only requires inserting the NSBI likelihood into Eq.~\eqref{eq:T_fts}. One subtlety is that this likelihood contains the background density $p_B$, which is never estimated, since the networks provide only the ratios $r$. Writing Eq.~\eqref{eq:ell_nsbi_toys} as $\log\mathcal{L}_{\rm NSBI}(\mu)=c+g(\mu)$, with the $\mu$-independent term $c=\log\mathcal{L}_B^{\rm shape}-\log N!$ and
\begin{equation}
  g(\mu)=-\nu(\mu)+\sum_{i=1}^{N_{\rm sim}}w_i^{\rm toy}\log\big[\nu(\mu)\,r(x_i;\mu)\big],
\end{equation}
the constant $c$ appears once in $\log\mathcal{L}(\mu_0)$ and once as a common factor $e^{c}$ inside the focus-weighted integral, and therefore cancels,
\begin{equation}
  T_{\rm FTS}(\mathcal{D};\mu_0) \approx -2\Big[g(\mu_0)-\log\sum_k e^{\,g(\mu_k)+\log(f(\mu_k)\Delta\mu)}\Big].
  \label{eq:T_fts_nsbi}
\end{equation}
The same cancellation occurs in the LRS. In practice, the per-event ratios $r(x_i;\mu_k)$ are evaluated once on the $\mu$ grid and combined with the rate terms to give $g(\mu_k)$ for each pseudo-experiment. The focus-weighted integral is then a single logsumexp over the grid, with weights $f(\mu_k)\Delta\mu$ that are computed once, and $T_{\rm FTS}$ is calibrated with the same pseudo-experiments as $T_{\rm LRS}$.

\subsection{Focus-function optimization}
\label{sec:focus_opt}
\begin{figure}[tb]
    \centering
    \includegraphics[width=\linewidth]{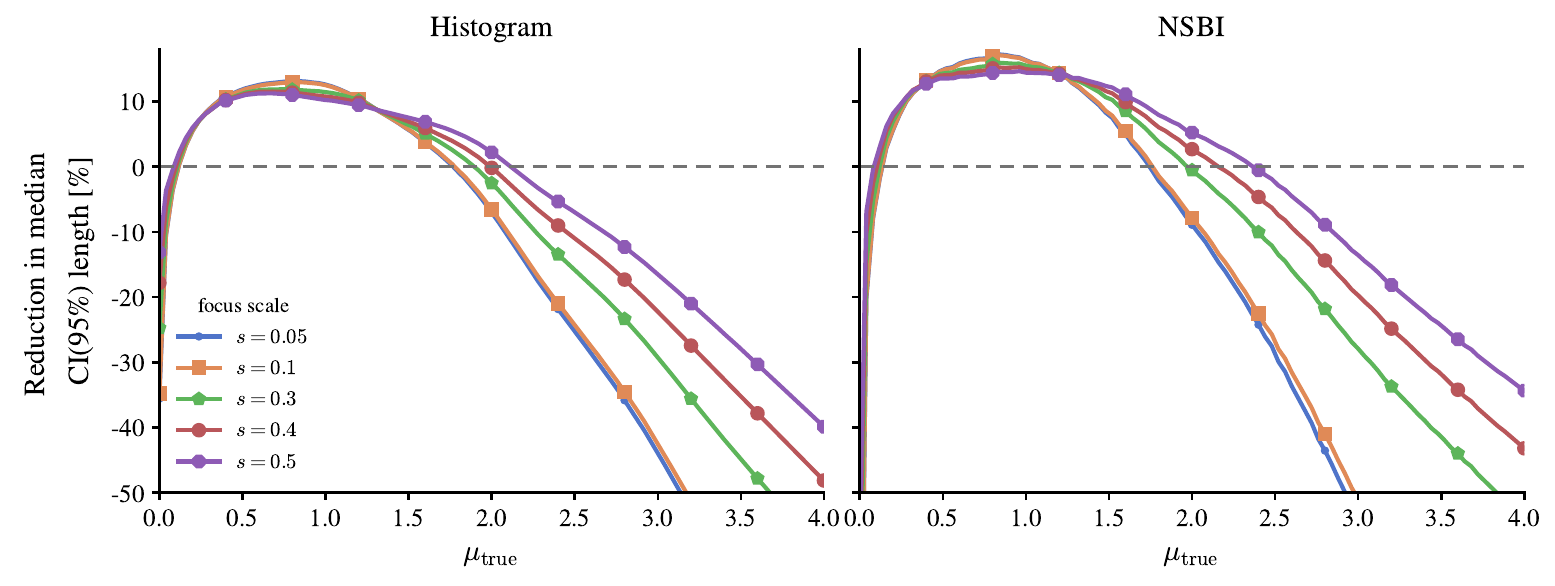}
    \caption{Reduction in the median length of the 95\% confidence interval (CI) from the FTS relative to the LRS as a function of $\mu_{\mathrm{true}}$, for focus scales $s=0.05$--0.5 ($m=1$, $\kappa=10$), in the histogram (left) and NSBI (right) analyses. Positive values mean that the FTS gives the shorter interval. }
    \label{fig:reduction_vs_width}
\end{figure}

The focus function is chosen to minimize the median length of the 95\% confidence interval at the SM point, $\mu_{\mathrm{true}}=1$, quoted as the reduction relative to the LRS on the same pseudo-experiments. We also require that the FTS is not worse than the LRS in the surrounding region, up to $\mu_{\mathrm{true}}\approx1.75$. The free parameters $m$, $s$ and $\kappa$ of Eq.~\eqref{eq:focus} are first explored with Bayesian optimization~\cite{Jones:1998,Snoek:2012,shahriari2016} using a Gaussian-process surrogate~\cite{Rasmussen:2005}, and then fixed with a dense grid scan, since near the optimum the differences between candidates are smaller than the Monte Carlo noise of a single evaluation. The details are given in Appendix~\ref{app:focusStudies}. The reduction decreases with the scale $s$ (Fig.~\ref{fig:reduction_vs_width}), depends only weakly on $m$ around 1, and changes negligibly between $\kappa=10$ and $\kappa=100$ (Fig.~\ref{fig:focus_scan}). We adopt $m=1$, $s=0.1$ and $\kappa=10$ for both analyses, which gives a reduction of $\approx 13\%$ for the histogram analysis and $\approx 16\%$ for NSBI at $\mu_{\mathrm{true}}=1$. 
Appendix~\ref{app:focusStudies} also describes studies of split-$t$ focus functions, which are wider above their center than below, and of focus functions with heavier tails. Both retain an advantage over the LRS across a wider range of $\mu_{\mathrm{true}}$ at a small cost in precision at the SM point.

\section{Results}
\label{sec:results}
We first compare the interval lengths of the four analyses, then look at individual pseudo-experiments, the robustness to the choice of focus function, and the computational cost.

\subsection{Interval lengths}
\begin{figure}[tb]
    \centering
    \includegraphics[width=\linewidth]{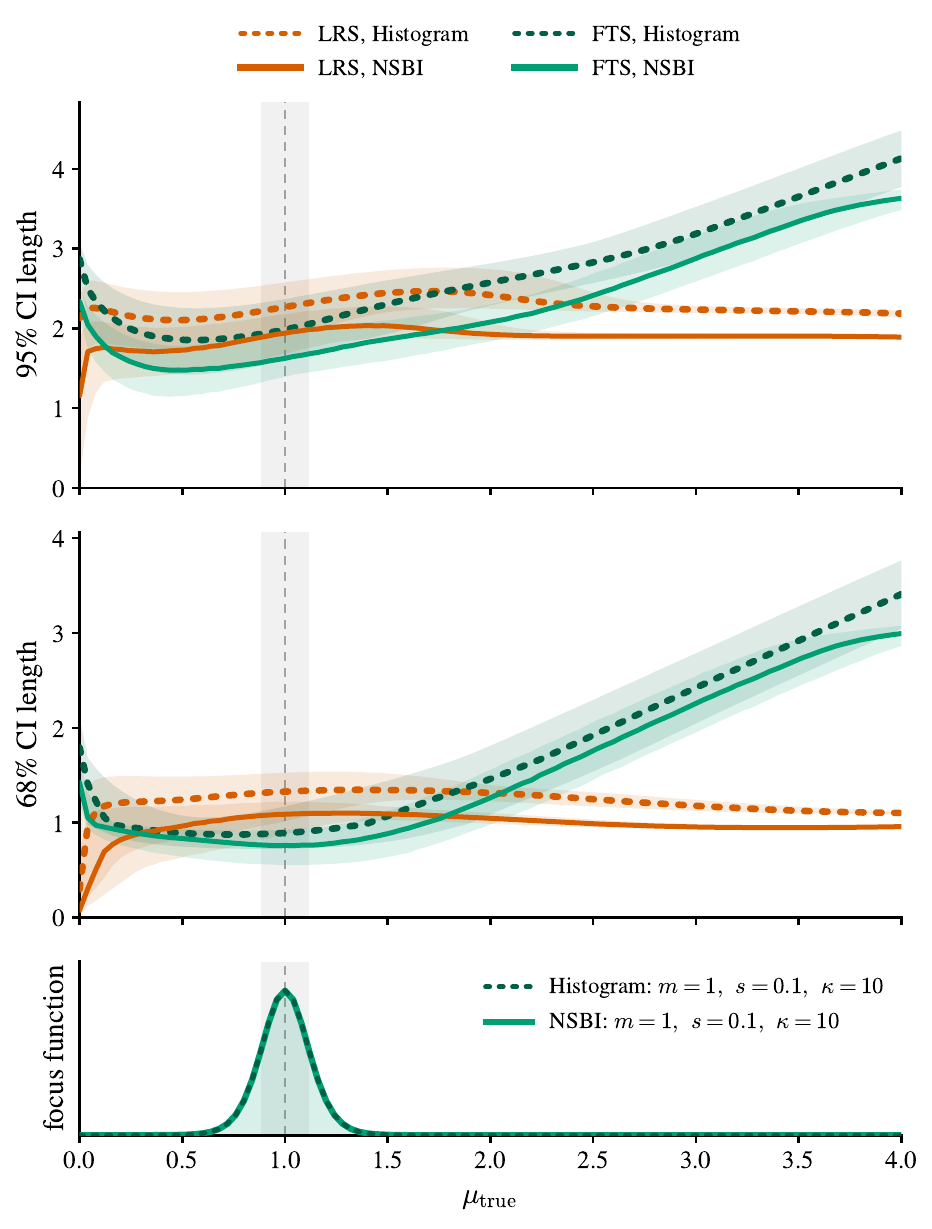}
    \caption{Median length of the 95\% (top) and 68\% (middle) confidence intervals as a function of $\mu_{\mathrm{true}}$ for the LRS (orange) and FTS (green), in the histogram (dashed) and NSBI (solid) analyses. Bands span the 25--75\% quantiles over pseudo-experiments. The bottom panel shows the focus function ($m=1$, $s=0.1$, $\kappa=10$), and the gray band marks $m\pm w$, where $w\approx1.16\,s$ is its half-width at half-maximum.}
    \label{fig:ci_length_vs_mu}
\end{figure}

Figure~\ref{fig:ci_length_vs_mu} compares the median lengths of the 68\% and 95\% confidence intervals of the four analyses as a function of $\mu_{\mathrm{true}}$. In both analyses, the FTS gives shorter intervals than the LRS near the focus and longer intervals at large $\mu_{\mathrm{true}}$. Near the SM point, the FTS and NSBI each improve the precision with respect to the histogram-based LRS baseline, and their combination gives the most precise results. The spread of the interval lengths is shown in Appendix~\ref{app:spread}.

Table~\ref{tab:ci_length} summarizes the comparison at the SM point. With the LRS, NSBI shortens the intervals of the histogram analysis by 18\% (15\%) at the 68\% (95\%) confidence level (CL), and the NSBI-based FTS analysis gives 43\% (29\%) shorter intervals than this histogram-based LRS baseline. Within the NSBI analysis, the FTS shortens the intervals by 30\% (16\%) at the 68\% (95\%) CL, compared with 33\% (13\%) in the histogram analysis. Conversely, NSBI shortens the FTS intervals by 15\% (18\%). The gains from the two approaches are therefore complementary.

\begin{table}[tb]
\centering
\caption{Median confidence-interval length at $\mu_{\mathrm{true}}=1$. The shorter interval of each pair is in bold.}
\label{tab:ci_length}
\begin{tabular}{lcccc}
\toprule
 & \multicolumn{2}{c}{68\% CI} & \multicolumn{2}{c}{95\% CI} \\
\cmidrule(lr){2-3} \cmidrule(lr){4-5}
Test & LRS & FTS & LRS & FTS \\
\midrule
Histogram & 1.33 & \textbf{0.89} & 2.27 & \textbf{1.98} \\
NSBI & 1.09 & \textbf{0.76} & 1.94 & \textbf{1.62} \\
\bottomrule
\end{tabular}
\end{table}

\begin{table*}[tb]
  \centering
  \begin{tabular}{lccc}
    \toprule
    Analysis + statistic & \shortstack{PE generation\\ {[$\mu$s/PE]}} & \shortstack{Computation\\ {[$\mu$s/PE]}} & \shortstack{Full\\ {[$\mu$s/PE]}}\\
    \midrule
    Histogram + LRS & $6.8\times10^{-2}$ & $1.1\times10^{-1}$ & $1.8\times10^{-1}$\\
    Histogram + FTS & $6.8\times10^{-2}$ & $1.3\times10^{-1}$ & $2.0\times10^{-1}$\\
    NSBI + LRS      & $1.9\times10^{3}$ & $1.6\times10^{-1}$ & $1.9\times10^{3}$\\
    NSBI + FTS      & $1.9\times10^{3}$ & $1.7\times10^{-1}$ & $1.9\times10^{3}$\\
    \bottomrule
  \end{tabular}
  \caption{Computing time per pseudo-experiment (PE) with the per-event Poisson sampler. PE generation is shared by both statistics, Computation is the statistic-specific cost, and Full is their sum. Times for the multinomial sampler are in Appendix~\ref{app:sampler}.}
  \label{tab:timing}
\end{table*}

\subsection{Individual pseudo-experiments}
\begin{figure*}[t]
    \centering
    \includegraphics[width=\linewidth]{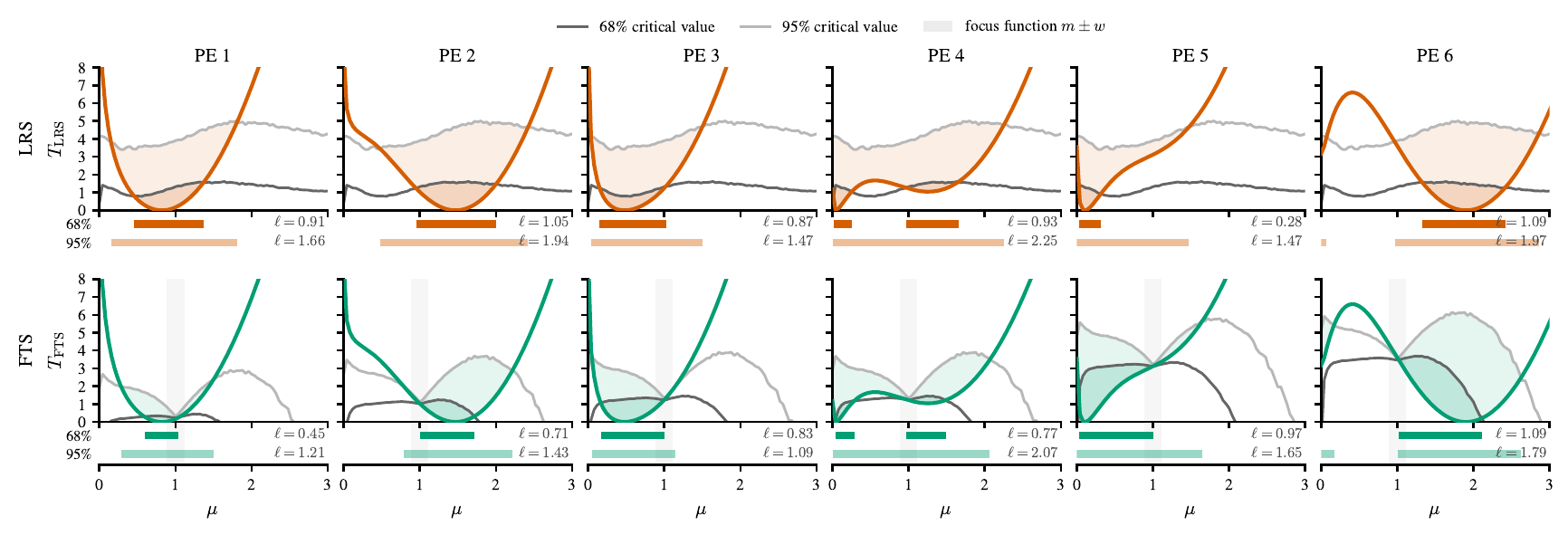}
    \caption{Test statistics as a function of $\mu$ for six pseudo-experiments at $\mu_{\mathrm{true}}=1$ (columns), for the LRS (top) and FTS (bottom), using the same pseudo-experiments in both rows. Gray lines are the 68\% and 95\% critical values, and bars the resulting confidence intervals with lengths $\ell$. The FTS curves and critical values are shifted so that the minimum of $T_{\mathrm{FTS}}$ is zero. The shaded band marks $m\pm w$ of the focus function ($m=1$, $s=0.1$, $\kappa=10$), where $w\approx1.16\,s$ is its half-width at half-maximum.}
    \label{fig:toy_examples}
\end{figure*}

To see how the two statistics differ for individual pseudo-experiments, Fig.~\ref{fig:toy_examples} shows them for six examples generated at $\mu_{\mathrm{true}}=1$. In some cases the confidence interval consists of two disjoint pieces, and its length is then reported as the sum of both.

\begin{figure*}[t]
    \centering
    \begin{subfigure}[t]{0.49\textwidth}
        \includegraphics[width=\linewidth]{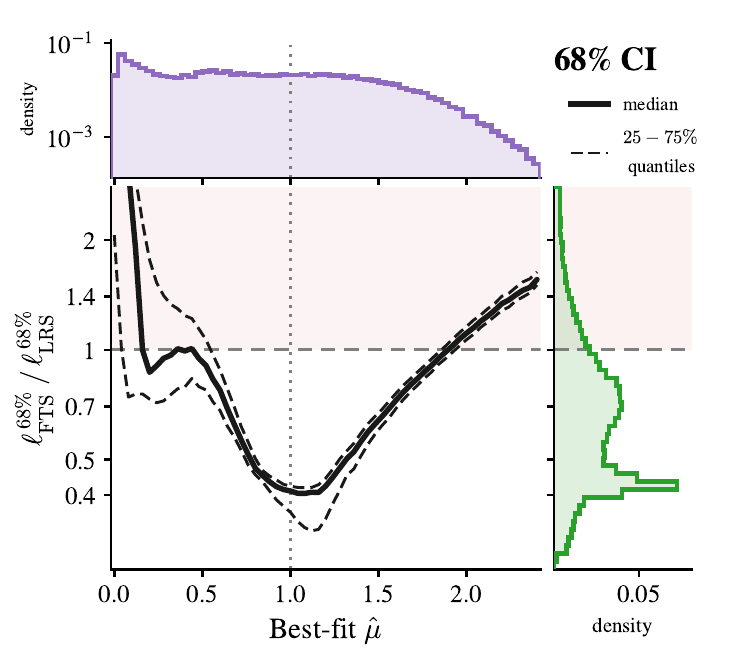}
        \caption{68\% CI}
    \end{subfigure}\hfill
    \begin{subfigure}[t]{0.49\textwidth}
        \includegraphics[width=\linewidth]{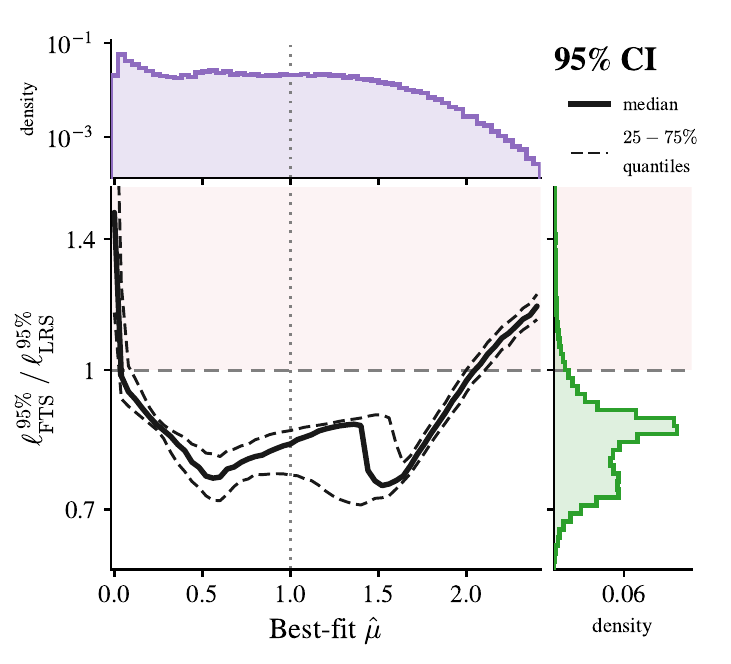}
        \caption{95\% CI}
    \end{subfigure}
    \caption{Ratio of the FTS and LRS confidence-interval lengths, $\ell_{\rm FTS}/\ell_{\rm LRS}$, against the maximum-likelihood estimate $\hat\mu$ for $5\times 10^5$ NSBI pseudo-experiments at $\mu_{\mathrm{true}}=1$ (dotted line), for the 68\% (a) and 95\% (b) intervals. Critical values were obtained with $5\times 10^4$ pseudo-experiments at each $\mu$ on the grid. The solid and dashed black lines are the median and the 25th and 75th percentiles in bins of $\hat\mu$. Below the gray dashed line at 1 the FTS interval is shorter, and the shaded region above it marks a longer FTS interval. The top and right panels show the distributions of $\hat\mu$ and of the ratio. The focus function has $m=1$, $s=0.1$ and $\kappa=10$.}
    \label{fig:ratio_vs_mle}
\end{figure*}

Figure~\ref{fig:ratio_vs_mle} shows which pseudo-experiments benefit most from the FTS, through the ratio of the FTS and LRS interval lengths as a function of the maximum-likelihood estimate $\hat\mu$, for NSBI pseudo-experiments generated at the SM point. The largest gains are seen for $\hat\mu$ near the center of the focus function. For pseudo-experiments with $\hat\mu$ far from the focus, the LRS gives the shorter intervals. The FTS interval is longer than the LRS one for a fraction 0.25 (0.08) of the pseudo-experiments at the 68\% (95\%) CL.

\subsection{Robustness to the choice of focus function}
Because the baseline focus function concentrates the power of the test near the SM point, the median FTS intervals become longer than the LRS ones at large $\mu_{\mathrm{true}}$ (Fig.~\ref{fig:ci_length_vs_mu}). If physics considerations call for an advantage over a wider range of $\mu$, the focus function can instead be chosen to remain robust across that region (Fig.~\ref{fig:focus_variants}). The baseline gives the largest reduction near $\mu_{\mathrm{true}}=1$. Making it wider above its center than below (a split-$t$ focus function), or giving it heavier tails, retains more of the reduction at larger $\mu_{\mathrm{true}}$, with a smaller reduction near $\mu_{\mathrm{true}}=1$. Since the critical values are recalibrated for each focus function, all variants have valid coverage. Further studies of the focus function variants are given in Appendix~\ref{app:focusStudies}.

\subsection{Computational cost}
Table~\ref{tab:timing} gives the computing time per pseudo-experiment (PE), where each pseudo-experiment at each of the 151 points of the $\mu$ grid counts as a separate PE, averaged over the calibration of the critical values and the scan of interval lengths and coverage. The timings are measured on a single Tesla T4 GPU (15\,GB). The histogram analysis uses $10^6$ pseudo-experiments per $\mu_0$ and the NSBI analysis uses $5\times10^4$, both for the calibration and for the scan. The cost splits into the generation of the pseudo-experiments, which is shared by the LRS and the FTS, and the cost specific to each statistic, that is, evaluating the test statistic at each point of the $\mu$ grid from the values of $\log\mathcal{L}(\mu_k)$, and obtaining its quantiles and the interval lengths. The FTS adds only one logsumexp per pseudo-experiment to the cost of the LRS. For NSBI, pseudo-experiment generation dominates, so this addition is negligible, and the total cost increases by less than 0.01\%. For the histogram analysis, where pseudo-experiments are faster to generate, the statistic-specific cost dominates and the FTS increases the total cost by 11\%. These timings do not include the effort of optimizing the analysis variables, the NSBI networks or the focus function.

\begin{table*}[tb]
  \centering
  \begin{tabular}{lccc}
    \toprule
    Analysis + statistic & \shortstack{PE generation\\ {[$\mu$s/PE]}} & \shortstack{Computation\\ {[$\mu$s/PE]}} & \shortstack{Full\\ {[$\mu$s/PE]}}\\
    \midrule
    Histogram + LRS         & $6.8\times10^{-2}$ & $1.1\times10^{-1}$ & $1.8\times10^{-1}$\\
    Histogram + FTS         & $6.8\times10^{-2}$ & $1.3\times10^{-1}$ & $2.0\times10^{-1}$\\
    NSBI + LRS, Poisson     & $1.9\times10^{3}$ & $1.6\times10^{-1}$ & $1.9\times10^{3}$\\
    NSBI + FTS, Poisson     & $1.9\times10^{3}$ & $1.7\times10^{-1}$ & $1.9\times10^{3}$\\
    NSBI + LRS, multinomial & $1.6\times10^{1}$ & $1.5\times10^{-1}$ & $1.6\times10^{1}$\\
    NSBI + FTS, multinomial & $1.6\times10^{1}$ & $1.7\times10^{-1}$ & $1.6\times10^{1}$\\
    \bottomrule
  \end{tabular}
  \caption{Computing time per PE with the per-event Poisson and the multinomial samplers, on the same GPU. Columns as in Table~\ref{tab:timing}.}
  \label{tab:timing_samplers}
\end{table*}

\section{Conclusions}
\label{sec:conclusion}
We have studied the interplay of the FTS and NSBI in an analysis for which NSBI is well motivated, the measurement of the off-shell Higgs boson signal strength in the four-lepton final state. Quantum interference and the small number of events meant that this analysis already used a Neyman construction, even in its traditional histogram-based version~\cite{ATLAS:2023dnm}, so the FTS can be adopted without changing the inference procedure.

At the SM point, the FTS shortens the confidence intervals relative to the LRS in both analyses, by 33\% (13\%) for the histogram analysis and by 30\% (16\%) for NSBI at the 68\% (95\%) CL. The gain from the FTS therefore persists once the analysis has been optimized with NSBI, and the NSBI-based FTS analysis is the most precise of the four, with 18\% shorter 95\% CL intervals than the histogram-based FTS analysis. In both analyses the gain decreases slowly with the scale of the focus function and depends weakly on its center near the SM point. The baseline focus function gives longer intervals than the LRS beyond $\mu_{\mathrm{true}}\approx\,$1.8. A split-$t$ focus function, which is wider above its center than below, extends this range to $\mu_{\mathrm{true}}\approx\,$2.6--2.8, at the cost of 1--2 percentage points near the SM point.

On the computational side, the FTS adds one logsumexp per pseudo-experiment, which increases the total cost by 11\% for the histogram analysis and by less than 0.01\% for NSBI, where pseudo-experiment generation dominates. An equivalent multinomial sampler makes NSBI pseudo-experiment generation about 120 times faster. With a single parameter of interest, quantile regression was not needed to estimate the critical values, but more expensive analyses could use it to accelerate the Neyman construction.

Our study required the signal strength to be non-negative and did not include systematic uncertainties. These results provide a first indication that the FTS can be combined with NSBI at negligible additional computational cost, and that the combination improves the precision of the measurement. Further studies are needed to explore their interplay in other physics settings, for example the impact of nuisance parameters, multi-parameter effective field theory measurements, and applications in neutrino and dark matter physics.

\begin{acknowledgments}
We thank Tae Hyoun Park for discussions about the dataset and pre-processing code, and Sean Benevedes for discussions about the NSBI network training. We thank Ann Lee and James Carzon for suggesting a Student-$t$ focus function and for their expertise on the FTS.\\
Chandramauli Agrawal acknowledges financial support from the University Grants Commission (UGC), India, in the form of a Senior Research Fellowship (NTA Ref. No. $231620108597$) during this research.

\end{acknowledgments}

\appendix
\makeatletter\@addtoreset{figure}{section}\makeatother
\renewcommand{\thefigure}{\thesection\arabic{figure}}

\section{Sampler timing comparison}
\label{app:sampler}
Table~\ref{tab:timing_samplers} compares the per-event Poisson sampler (i) used for the results with the equivalent multinomial sampler (ii) of Sec.~\ref{sec:pseudo}, on the same GPU and normalized as in Table~\ref{tab:timing}. For NSBI, sampler (ii) generates pseudo-experiments about 120 times faster, since its cost per pseudo-experiment scales with $\nu$ rather than with the number of simulated events. The statistic-specific cost is unchanged.

\section{Focus function studies}
\label{app:focusStudies}
The focus-function parameters were explored with Bayesian optimization~\cite{Jones:1998,Snoek:2012,shahriari2016} (Gaussian-process surrogate~\cite{Rasmussen:2005}, \texttt{scikit-optimize}~\cite{skopt}) and then with a dense grid scan over $m$, $s$ and $\kappa$. Close to the optimum, the differences between candidates fall below the resolution of the $\mu$ grid and the Monte Carlo noise of a single evaluation, so the final values are taken from the grid scan. The scan uses the same pseudo-experiments for all candidates and for the LRS, so that differences are paired, and eight independent seeds give the error bars.

\begin{figure}[tb]
    \centering
    \includegraphics[width=\linewidth]{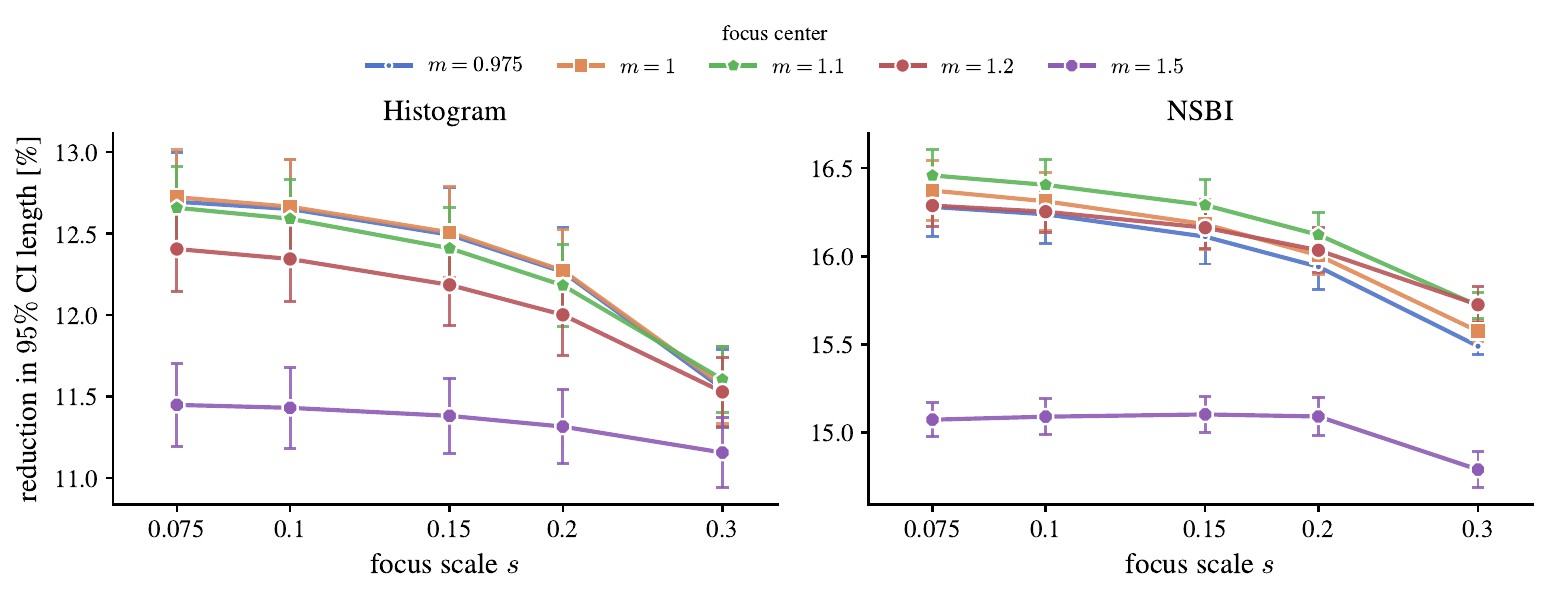}
    \includegraphics[width=\linewidth]{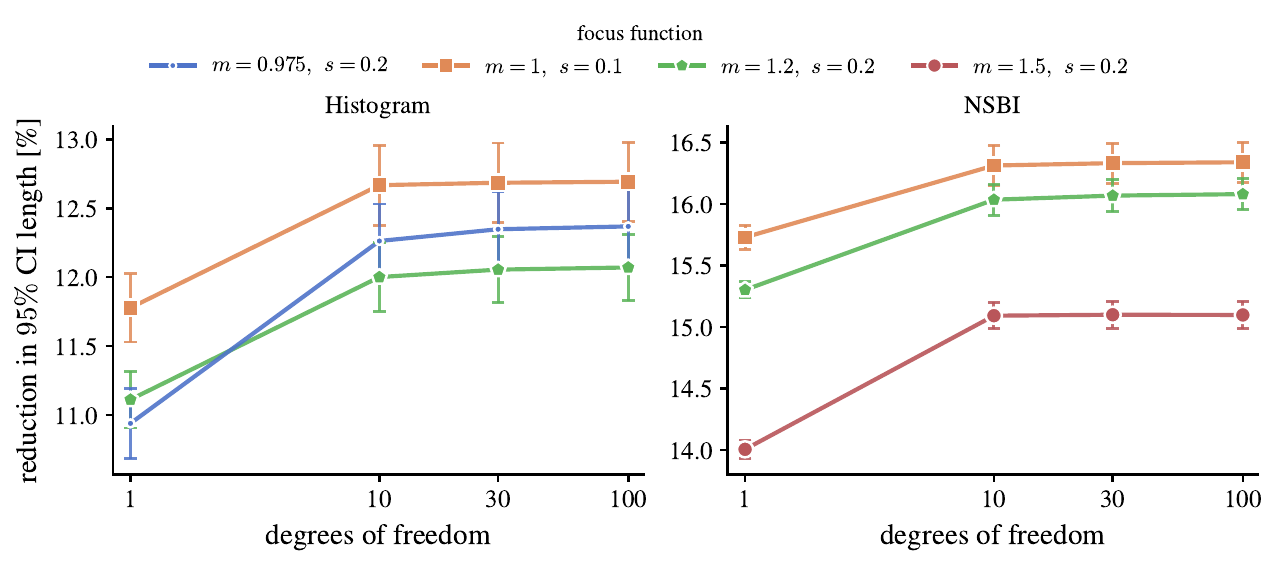}
    \caption{Reduction in the median 95\% CI length from the FTS relative to the LRS at $\mu_{\mathrm{true}}=1$, in the histogram (left) and NSBI (right) analyses. \emph{Top:} as a function of the focus scale $s$ for five centers $m$ ($\kappa=10$). \emph{Bottom:} as a function of $\kappa$ for four $(m,s)$ choices. Points are the mean over eight independent sets of pseudo-experiments, and error bars the standard deviation between sets.}
    \label{fig:focus_scan}
\end{figure}

Figure~\ref{fig:focus_scan} shows how the reduction at $\mu_{\mathrm{true}}=1$ depends on the focus parameters. In both analyses it grows slowly as $s$ decreases and levels off below $s\approx0.1$, is nearly the same for centers $0.975\le m\le1.2$ and smaller for $m=1.5$, and changes negligibly between $\kappa=10$ and $\kappa=100$, while the Cauchy limit $\kappa=1$ gives a smaller reduction. Since smaller scales give no significant gain, we fix $m=1$, $s=0.1$ and $\kappa=10$ in all results.

\begin{figure}[tb]
  \centering
  \includegraphics[width=\linewidth]{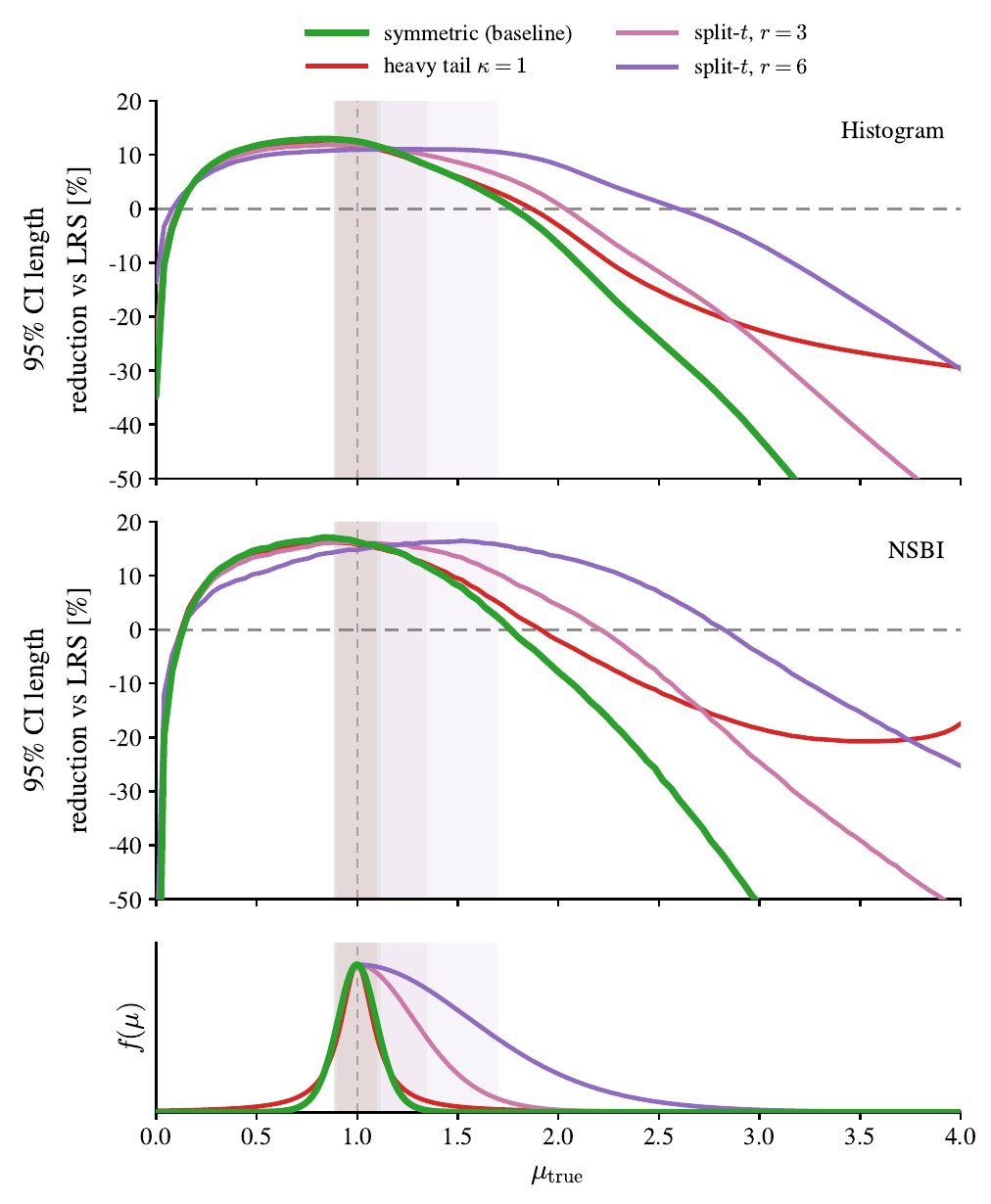}
  \caption{\emph{Top and middle:} reduction in the median 95\% CI length from the FTS relative to the LRS as a function of $\mu_{\mathrm{true}}$, in the histogram (top) and NSBI (middle) analyses, for the focus functions shown below. Positive values mean that the FTS gives the shorter interval. \emph{Bottom:} the focus functions, normalized to unit peak, showing the baseline ($m=1$, $s=0.1$, $\kappa=10$), the heavy-tailed variant with $\kappa=1$, and the split-$t$ variant with $r=6$ ($r=3$) (Eq.~\eqref{eq:split_t}), whose scale above $m$ is six (three) times that below. The shaded bands span the half-width at half-maximum on each side of $m$, from $m-w$ to $m+r\,w$ for the split-$t$ variants. The dashed line marks $m=1$.}
  \label{fig:focus_variants}
\end{figure}

Figure~\ref{fig:focus_variants} compares the baseline with focus functions that put more weight at larger $\mu$. Besides a heavy-tailed variant with $\kappa=1$, we consider a split-$t$ focus function, which has the form of Eq.~\eqref{eq:focus} with the same $m$ and $\kappa$ as the baseline but a different scale on each side of the peak, 
\begin{equation}
  f(\mu)\propto\Big[1+\tfrac{1}{\kappa}\Big(\tfrac{\mu-m}{s_\pm}\Big)^2\Big]^{-(\kappa+1)/2},
  \label{eq:split_t}
\end{equation}
with $s_-=s$ for $\mu<m$ and $s_+=r\,s$ for $\mu\ge m$. The factor $r$ widens the focus function towards larger $\mu$, and $r=1$ recovers the baseline. Both the heavy-tailed and the split-$t$ ($r=3$, 6) variants maintain shorter FTS than LRS intervals up to larger $\mu_{\mathrm{true}}$. For $r=6$, this holds up to $\mu_{\mathrm{true}}\approx{}2.6 $ for the histogram analysis and 2.8 for NSBI, compared with 1.8 for the baseline. This comes at the cost of a reduction about 1--2 percentage points smaller near $\mu_{\mathrm{true}}=1$.

\section{Spread of the interval lengths}
\label{app:spread}
\begin{figure}[tb]
  \centering
  \includegraphics[width=\linewidth]{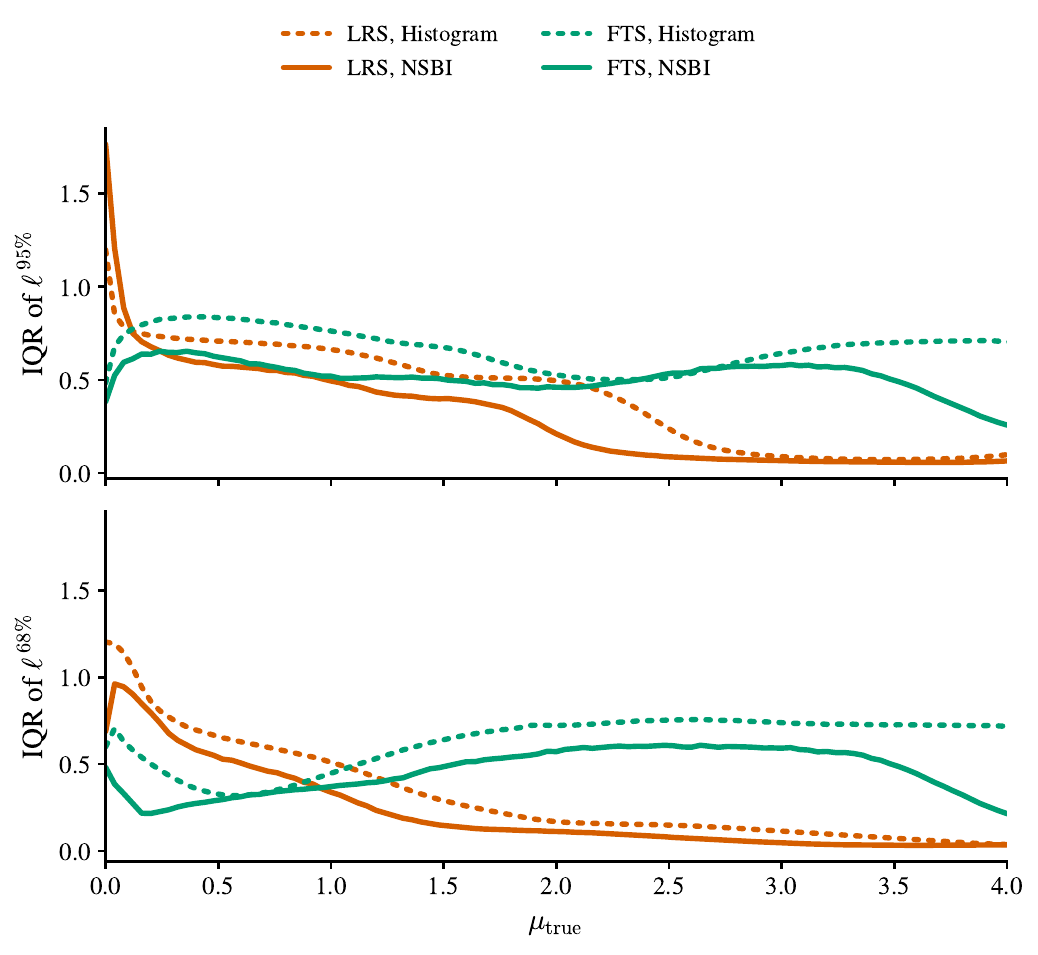}
  \caption{Interquartile range of the confidence-interval length, the difference between its 75th and 25th percentiles, as a function of $\mu_{\mathrm{true}}$ for the 95\% (top) and 68\% (bottom) intervals. Results are shown for the LRS (orange) and FTS (green), in the histogram (dashed) and NSBI (solid) analyses, with $10^6$ (histogram) and $5\times10^4$ (NSBI) pseudo-experiments at each $\mu_{\mathrm{true}}$.}
  \label{fig:ci_spread_iqr}
\end{figure}

Figure~\ref{fig:ci_spread_iqr} shows the spread of the interval lengths for the baseline focus function, measured by their interquartile range. Near the SM point, the FTS and LRS intervals have a similar spread at 95\% CL, while at 68\% CL the FTS intervals have the smaller spread for $\mu_{\mathrm{true}}\lesssim1$. At larger $\mu_{\mathrm{true}}$, the LRS intervals have the smaller spread. Close to the boundary at $\mu_{\mathrm{true}}=0$, the spread of the LRS intervals rises sharply, while that of the FTS intervals does not, consistent with the interval lengths in Fig.~\ref{fig:ci_length_vs_mu}.

\clearpage
\bibliography{references}

\end{document}